\documentclass[lettersize,journal]{IEEEtran}
\usepackage{amsmath,amsfonts, tabularx, booktabs}
\usepackage{algorithmic}
\usepackage{algorithm}
\usepackage{array}
\usepackage[caption=false,font=normalsize,labelfont=sf,textfont=sf]{subfig}
\usepackage{textcomp}
\usepackage{stfloats}
\usepackage{url}
\usepackage{booktabs}
\usepackage{verbatim}
\usepackage{graphicx}
\usepackage{cite}
\usepackage{bbm, bm, multirow}
\usepackage{bbold}
\usepackage{xcolor}
\usepackage{orcidlink}
\usepackage{hyperref}
\hypersetup{
    colorlinks=true,
    citecolor=pink,
    linkcolor=pink,
    urlcolor=pink
}
\begin{document}

\title{Noise Disentanglement via Cross-Reconstruction for Noise-Robust Speaker Verification}
\author{Chong-Xin Gan\orcidlink{0000-0003-2121-5935},
Youzhi Tu\orcidlink{0000-0002-9580-2414},
Zhe Li\orcidlink{0000-0002-0519-7434},
Zezhong Jin\orcidlink{0009-0001-0828-2933},
Lishi Zuo\orcidlink{0000-0002-7234-289X},
Man-Wai Mak\orcidlink{0000-0001-8854-3760},
Peter Bell\orcidlink{0000-0002-9597-9615},
Kong Aik Lee\orcidlink{0000-0001-9133-3000}
\thanks{Chong-Xin Gan, Youzhi Tu,  Zezhong Jin, Lishi Zuo, Man-Wai Mak, and Kong Aik Lee are with the Department of Electrical and Electronic Engineering, The Hong Kong Polytechnic University, Hong Kong SAR
(email: chong-xin.gan@connect.polyu.hk; youz.tu@polyu.edu.hk; enmwmak@polyu.edu.hk;  zezhong.jin@connect.polyu.hk; kong-aik.lee@polyu.edu.hk).

Zhe Li is with Department of Electrical Engineering, Stanford University, Stanford, CA 94305, USA (e-mail:zhelee@stanford.edu)

Peter Bell is with the Center for Speech Technology Research,
The University of Edinburgh, United Kingdom (e-mail:
Peter.Bell@ed.ac.uk).}
}

\markboth{Journal of \LaTeX\ Class Files,~Vol.~14, No.~8, August~2021}%
{Shell \MakeLowercase{\textit{et al.}}: A Sample Article Using IEEEtran.cls for IEEE Journals}


\maketitle

\begin{abstract}
Traditional noise-robust speaker verification methods uniformly denoise noisy speech with a front-end speech enhancement module, either pretrained or trained from scratch, before extracting speaker embeddings. Recent studies have shown promising results using dual-branch architectures to disentangle speaker information from noise through an auxiliary self-reconstruction task. However, self-reconstruction alone does not explicitly prevent the noise branch from retaining speaker information, potentially providing a shortcut that undermines the disentanglement. To address this limitation, we propose a \underline{C}ross-\underline{R}econstruction framework based on independently augmented views of the same speech segment for \underline{N}oise \underline{D}isentanglement ({\bfseries\scshape Crnd}). Two lightweight encoders separately encode noisy speech and the corresponding injected noise. The speech representation extracted from one noisy view is combined with the noise representation associated with another view to reconstruct the latter’s input features, encouraging the speech encoder to preserve speaker information shared across views while reducing noise dependence. The resulting speech representation is subsequently fed into a speaker encoder for supervised speaker classification. Meanwhile, a multi-view contrastive objective further promotes embedding consistency across noisy views while enhancing inter-speaker separation. Experimental results on multiple noise-contaminated datasets demonstrate the effectiveness of the proposed framework across diverse noise conditions.
\end{abstract}


\section{Introduction}

\IEEEPARstart{S}{peaker} verification (SV) aims to determine whether a given speech utterance belongs to a claimed speaker \cite{mak2020machine, tu2022survey, wang2024overview}. Its ability to verify identity using voice has enabled a wide range of applications, including forensic investigation \cite{campbell2009forensic} and financial fraud prevention \cite{chen2021real}. In recent years, advances in deep neural networks (DNNs) have substantially improved SV performance. Compared with earlier GMM-based $i$-vector systems \cite{dehak2010front}, DNN-based approaches \cite{desplanques2020ecapa, snyder2018x, zhang2022mfa, tu2025confusionformer, okabe2018attentive} could produce more discriminative speaker representations and have become the predominant paradigm in modern SV systems. These systems are typically trained to distinguish speakers in the training set and subsequently used to extract embeddings for verifying previously unseen speakers. In parallel, the availability of large-scale datasets, including VoxCeleb \cite{nagrani2020voxceleb, chung2018voxceleb2} and CN-Celeb \cite{fan2020cn}, has further improved the performance of SV. Together with sophisticated loss functions \cite{li2023discriminative, li2022real, chung2020defence, gan2024asymmetric, li2026xi+, wan2018generalized, zhang17d_interspeech} and effective data augmentation strategies \cite{snyder2015musan, ko2017study, wang2020investigation, li2026bayesian}, these developments enable DNN-based speaker embedding networks to achieve strong performance even with a simple cosine similarity backend. More recently, large speech foundation models, such as HuBERT \cite{hsu2021hubert} and WavLM \cite{chen2022wavlm}, have continued to push the limits of SV performance by leveraging representations learned through self-supervised pretraining on large-scale unlabeled speech data.

Despite these advances, maintaining reliable SV performance in noisy environments remains challenging, particularly under severe noise or mismatched training and test conditions. Although conventional data augmentation can substantially improve SV performance under relatively clean conditions, its effectiveness may be limited in heavily noise-contaminated environments. In real-world scenarios, background noise can obscure speaker-discriminative cues and introduce undesirable variability into speaker embeddings, thereby degrading overall performance. To address this issue, substantial research efforts have been devoted to improving the noise robustness of SV. Existing approaches can be broadly categorized into two paradigms: speech enhancement (SE)-based methods, which enhance noisy speech before speaker embedding extraction, and SE-free methods, which learn noise-robust speaker representations without an explicit enhancement module.

The former category typically employs an SE network, either pretrained \cite{shi20_odyssey, cui2025reducing, gan2026unet} or trained from scratch \cite{shon19b_interspeech, kim22b_interspeech, gao22c_interspeech, ma2024gradient, li2021gradient}, to denoise speech in the waveform \cite{wang2021tstnn} or time$\textendash$frequency (T$\textendash$F) \cite{li2024effectiveness} domain before speaker embedding extraction. Although well-trained SE networks can effectively suppress noise, their training objectives typically prioritize speech quality or intelligibility \cite{defossez20_interspeech} rather than speaker discrimination. This objective mismatch may cause the front-end denoiser to suppress speaker-discriminative cues along with noise or introduce artifacts that adversely affect SV performance. To mitigate this mismatch, joint optimization of SE and SV has been extensively studied, allowing the SV loss to guide front-end processing toward preserving speaker-relevant information. Notably, many of these methods adopt UNet, originally developed for biomedical image segmentation \cite{ronneberger2015u}, for speech enhancement by treating T--F representations as two-dimensional feature maps. Its encoder--decoder architecture captures temporal and spectral patterns at multiple scales, while skip connections preserve the local details to facilitate the ratio-mask estimation. The estimated mask is applied to the input features through element-wise multiplication to suppress noise. Some joint-training frameworks retain an auxiliary enhancement objective alongside the speaker classification loss, balancing clean feature reconstruction with speaker differentiation. Nevertheless, jointly training an SE module and a speaker encoder could inevitably increase training complexity and computational cost, whereas using a pretrained SE model may leave the mismatch between enhancement and verification objectives unresolved.

Meanwhile, SE-free methods have also shown promising results \cite{cai2020within, cho2025multi, sun2023noise, xing24_interspeech}. Earlier studies encouraged consistency between speaker embeddings extracted from noisy speech and their clean counterparts to improve noise robustness \cite{cai2020within}. Such approaches constrain the resulting embeddings but do not explicitly separate speech-related information from noise-related variability. More recently, disentanglement-based approaches \cite{xing24_interspeech, sun2023noise} have explored dual-branch architectures trained with auxiliary reconstruction objectives to separate speaker information from noise. In a typical formulation, noisy input features are processed by two branches: a speech branch and a noise branch. The speech representation is fed into a speaker encoder for embedding extraction, and concatenated with the noise representation as input to a decoder that reconstructs the original noisy features. The entire framework is jointly optimized using reconstruction and speaker classification losses, with the aim of encouraging the speech branch to preserve speaker-discriminative speech information and the noise branch to capture noise-related variability.

Despite its effectiveness, self-reconstruction alone does not ensure the intended separation between speech and noise. The same noisy acoustic features are fed into both the speech and noise encoders, whose outputs are concatenated and passed to a shared decoder to reconstruct the original input. The reconstruction loss measures how accurately the combined representations recover the input but does not specify what each branch should encode. Although speaker classification encourages the speech branch to preserve speaker-discriminative information, it does not prevent the noise branch from retaining the same information. Alternatively, the speech representation may contain sufficient information to reconstruct the noisy input independently, allowing the decoder to ignore the noise branch. Consequently, residual noise-related information may remain in the speech representation despite accurate self-reconstruction.

To address these limitations, we propose cross-reconstruction for noise disentanglement ({\bfseries\scshape Crnd}), a framework that use independently noise-augmented views of the same speech segment. Unlike methods that derive both representations from noisy speech, our framework employs two lightweight encoders to separately process the acoustic features of noisy speech and the corresponding additive noise. Using noise-only features as input restricts the noise branch from accessing target-speaker information. We then swap the latent noise representations across views: the speech representation from one view is combined with the noise representation of another view to reconstruct the latter's input features. Since the views share identical speech content but contain independently sampled noise, this objective encourages the speech branch to preserve shared speech information while reducing its dependence on view-specific noise. 

To complement reconstruction at the acoustic feature level, we introduce a multi-view contrastive objective at the speaker embedding level. This objective encourages consistency among embeddings extracted from different noisy views of the same segment while maintaining separation between speakers. The framework is jointly trained using cross-reconstruction, speaker classification, and multi-view contrastive losses. At inference, the noise encoder and reconstruction decoder are discarded, and only the speech encoder and speaker encoder are retained.

In summary, the main contributions of this work are as follows:
\begin{itemize}
    \item We formulate a cross-reconstruction objective that swaps latent noise representations across independently augmented views, encouraging the speech branch to preserve shared speech information while reducing its dependence on view-specific noise.
    \item We introduce a multi-view contrastive objective that extends pairwise embedding alignment to multiple noisy views, promoting embedding consistency across noise conditions while maintaining inter-speaker separation.
    \item We evaluate CRND under in-domain and out-of-domain noise, demonstrating its effectiveness across diverse interference types and SNRs, including severely noise-contaminated conditions.
\end{itemize}

\section{Related Work}
In this section, we review previous studies on noise-robust SV.
\subsection{SE-based Noise-Robust SV}

SE-based methods suppress noise before speaker embedding extraction using either independently pretrained enhancement models or jointly trained front ends. For example, Shon \textit{et al.} \cite{shon19b_interspeech} proposed VoiceID loss, which exploit the feedback from a pretrained speaker embedding network to train a ratio-mask estimator for speaker-oriented enhancement. Kim \textit{et al.} \cite{kim22b_interspeech} introduced ExU-Net, adapting the U-Net architecture for noisy SV and jointly optimizing feature enhancement and SV. To accommodate the differences in convergence behaviors between the SE and SV, Gao \textit{et al.} \cite{gao22c_interspeech} investigated joint and semi-joint training strategies within a UNet-DenseNet framework. The semi-joint strategy freezes the enhancement module when overfitting is detected while continuing to optimize the speaker encoder. Gradient weighting \cite{ma2024gradient} identifies potential enhancement artifacts through the differences in gradient-based importance between the enhanced speech and its clean counterpart, assigning greater weights to these regions during denoising training.

More recently, ParaNoise-SV \cite{kim2025paranoise} employs parallel noise extraction and speech enhancement U-Nets, using explicitly modeled noise information to guide enhancement. Diffusion-based approaches \cite{kim2024diff} explores iterative denoising to refine speaker representations. Another approach \cite{gan2026unet} exploits the complementary information in noisy and enhanced speech by fusing their acoustic features through a U-Net before speaker embedding extraction.

\subsection{SE-free Noise-Robust SV}
SE-free methods improve the robustness of speaker representations without explicitly enhancing the input speech. Within-sample variability-invariant learning \cite{cai2020within} encourages consistent embeddings between clean utterances and their noisy counterparts. Gradient regularization \cite{li2021gradient} instead aligns optimization directions across clean and noisy training data to reduce noise-related interference in speaker representation learning.

Disentanglement-based methods explicitly separate speaker-related information from noise-related variability. Noise-disentanglement metric learning \cite{sun2023noise} combines reconstruction with distribution optimization to learn noise-robust speaker representations. This direction was further explored through embedding-level disentanglement, clean--noisy alignment, and adversarial training to suppress acoustic-condition information \cite{xing24_interspeech}. An auto-encoder-based framework \cite{nam24b_interspeech} also divides speaker embeddings into speaker-related and residual components, enabling refinement without modifying the underlying embedding extractor.

\section{Methodology}
The proposed method follows a two-stage training procedure. In Stage I, a speaker encoder is pretrained using a supervised speaker classification objective. In Stage II, the pretrained speaker encoder is fine-tuned jointly with the proposed disentanglement module on noise-contaminated speech using three complementary objectives: speaker classification, multi-view contrastive learning, and cross-reconstruction.
\begin{figure*}[t]
    \centering
    \includegraphics[width=0.95\linewidth]{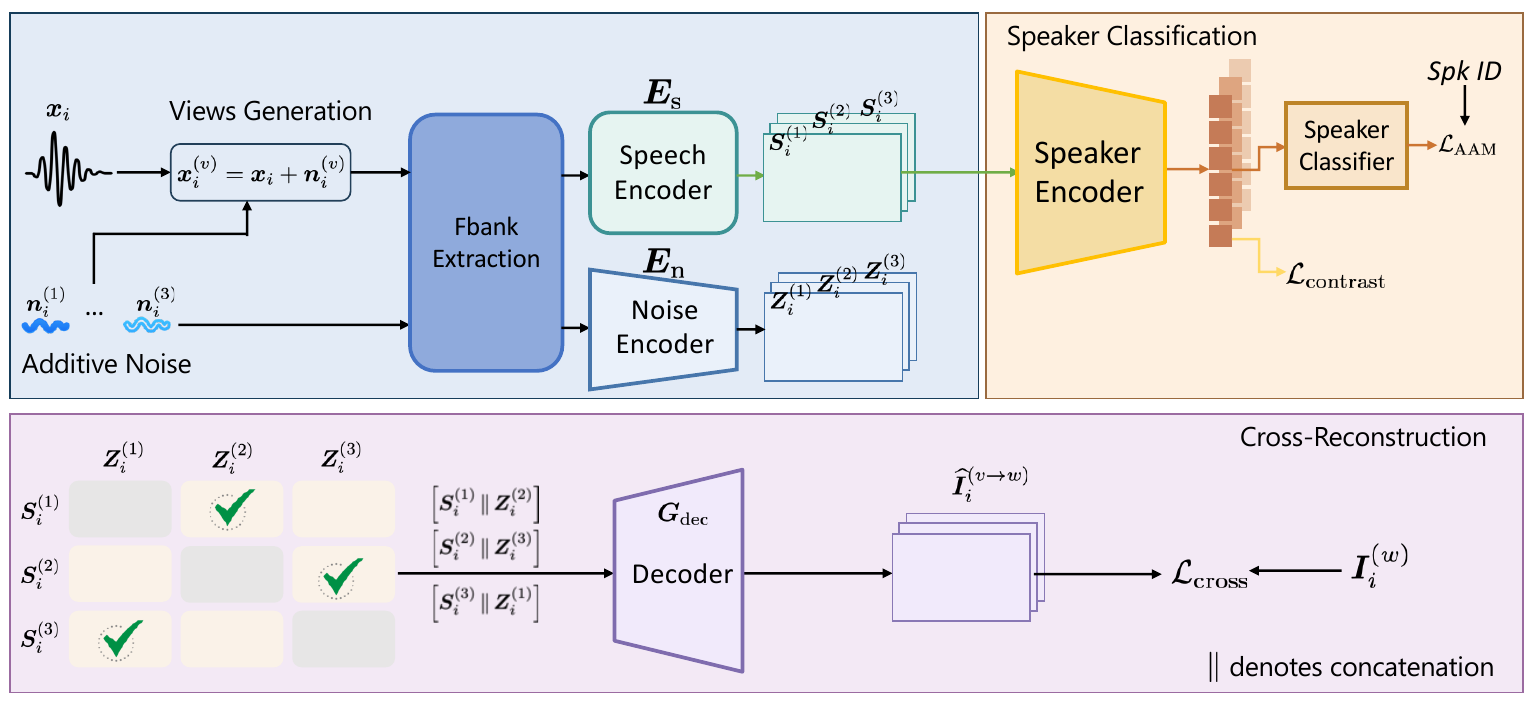}
     \caption{Overview of the proposed cross-reconstruction framework for noise-robust SV, illustrated with $V=3$ augmented views. The speech and noise encoders separately process noisy speech and the corresponding additive noise. Latent representations are swapped across views to reconstruct the target-views' acoustic features. The entire network is jointly trained by the cross-reconstruction loss (Section~\ref{sec:cross_reconstruction}), multi-view contrastive loss (Section~\ref{sec:multi_view_contrastive}), and speaker classification loss. Only the speech encoder and speaker encoder are retained during inference.}
    \label{fig:placeholder}
\end{figure*}
\subsection{Speaker Encoder Training}
Given an annotated dataset $\mathcal{D} = \{(\bm{u}_i, y_i)\}_{i=1}^{N}$ that consists of $N$ utterances, where $\bm{u}_i$ denotes an utterance and $y_i$ is its corresponding speaker label, we randomly extract a short segment $\bm{x}_i$ from $\bm{u}_i$. The segment $\bm{x}_i$ is augmented with additive noise or reverberation and then converted into a sequence of acoustic features $\bm{I}_{i,1:H} = (\bm{I}_{i,1}, \ldots, \bm{I}_{i,H})$, where $H$ denotes the number of frames and $\bm{I}_{i,t}$ is a $d$-dimensional feature vector at frame $t$. 

The speaker encoder comprises three components: a frame-level feature extractor, a statistics pooling layer, and an embedding projection layer. The feature extractor maps the input acoustic features into frame-level representations. Early systems, such as the original x-vector system \cite{snyder2018x}, only use conventional statistics pooling to compute the unweighted mean and standard deviation across frames. Many subsequent speaker encoders, including ECAPA-TDNN \cite{desplanques2020ecapa}, incorporate an attention mechanism to emphasize informative frames during pooling. In particular, attentive statistics pooling computes weighted means and standard deviations along the time dimension using learned attention weights. These statistics are concatenated into a fixed-dimensional utterance-level representation, which is subsequently projected to a speaker embedding space.

In Stage I, the speaker encoder and a speaker classification head are jointly trained using the additive angular margin (AAM) softmax loss. Specially, the speaker embedding vectors and classifier weights are $\ell_2$-normalized, and an additive angular margin is added to the target class to encourage intra-speaker compactness and inter-speaker separation. For a mini-batch containing $B$ speech segments, the loss is defined as
\begin{equation}
\begin{aligned}
&\mathcal{L}_{\mathrm{AAM}} = \\
&\quad -\frac{1}{B}\sum_{i=1}^{B}
\log
\frac{
    \exp\left(s\cos(\theta_{i,y_i}+m)\right)
}{
    \exp\left(s\cos(\theta_{i,y_i}+m)\right)
    + \displaystyle\sum_{\substack{c=1\\c\neq y_i}}^{C}
    \exp\left(s\cos\theta_{i,c}\right)
}.
\end{aligned}
\end{equation}
where $C$ denotes the number of training speakers, $\theta_{i,c}$ is the angle between the embedding of segment $\bm{x}_i$ and the classifier weight vector for class $c$, $m$ is the angular margin, and $s$ is the scaling factor. AAM softmax is widely used to learn discriminative speaker embeddings. Rather than training the entire framework from scratch, we initialize the speaker encoder and classifier in Stage II with their Stage I parameters, providing a speaker-discriminative starting point for subsequent joint optimization.
\subsection{Self-Reconstruction-Based Disentanglement}
A representative self-reconstruction-based formulation processes noisy acoustic features $\bm{I}_i$ using a speech encoder $E_{\mathrm{s}}$ and a noise encoder $E_{\mathrm{n}}$ \cite{sun2023noise}. Their output representations are concatenated and passed to a decoder $G_{\mathrm{dec}}$ to reconstruct the original input:
\begin{equation}
    \widehat{\bm{I}}_i
    = G_{\mathrm{dec}}\left([
        E_{\mathrm{s}}(\bm{I}_i),
        E_{\mathrm{n}}(\bm{I}_i)
    ]\right).
\end{equation}
The self-reconstruction loss is defined as
\begin{equation}
    \mathcal{L}_{\mathrm{self}}
    = \frac{1}{B}\sum_{i=1}^{B}
    \ell_{\mathrm{rec}}\left(
        \widehat{\bm{I}}_i,\bm{I}_i
    \right),
\end{equation}
where $B$ denotes the mini-batch size and $\ell_{\mathrm{rec}}$ is the reconstruction criterion. Joint training with self-reconstruction and speaker classification losses encourages the speech and noise branches to capture speech-related and noise-related information, respectively.

However, the reconstruction loss constrains the combined representations without determining how information is allocated between the branches. Since both encoders receive the same noisy input, the noise branch may retain target-speaker information, while noise-related information may remain in the speech representation. 
\subsection{Noise Disentanglement via Cross-Reconstruction}
\label{sec:cross_reconstruction}
The proposed disentanglement module comprises a speech encoder, a noise encoder, and a shared reconstruction decoder, trained through cross-reconstruction across independently augmented views. Unlike the dual-branch methods that derive both representations from noisy speech \cite{sun2023noise}, the two networks encode noisy speech and the corresponding additive noise separately, restricting the noise branch's access to target-speaker information.

\paragraph{Generation of noisy views}
Given a speech segment $\bm{x}_i$, we generate $V \geq 2$ noisy views by independently sampling on noise sources and selection of noise levels:
\begin{equation}
    \bm{x}_i^{(v)} = \bm{x}_i + \bm{n}_i^{(v)},
    \quad v = 1, \ldots, V,
\end{equation}
where $\bm{n}_i^{(v)}$ denotes the additive noise scaled according to the target SNR for view $v$. All views share the same temporally aligned speech segment but contain independently sampled noise. The number of views can be varied without modifying the network architectures or increasing the number of model parameters. The noisy speech and corresponding scaled noise are converted into log-Mel filterbank features, denoted by $\bm{I}_i^{(v)}$ and $\bm{N}_i^{(v)}$, respectively. The noise features are required only during training.

\paragraph{Speech and noise encoders.}
A speech encoder $E_{\mathrm{s}}$ and a noise encoder $E_{\mathrm{n}}$ separately extract speech and noise representations:
\begin{equation}
\begin{aligned}
    \bm{S}_i^{(v)} &= E_{\mathrm{s}}(\bm{I}_i^{(v)}),\\
    \bm{Z}_i^{(v)} &= E_{\mathrm{n}}(\bm{N}_i^{(v)}).
\end{aligned}
\end{equation}
The speech and noise encoders use ResNet-based architectures with independent parameters, with each encoder shared across all augmented views. Both employ residual convolutional blocks with temporal dilation to capture contextual information at multiple scales. To maintain dimensional compatibility with the filterbank input expected by the pretrained speaker backbone, the speech encoder preserves the input time--frequency resolution without downsampling or upsampling and produces a single-channel representation. The noise encoder instead applies three downsampling stages along both the time and frequency axes to produce a compact representation for reconstruction.

\paragraph{Cross-reconstruction and decoder.}
For any two distinct views $v$ and $w$, the decoder combines the speech representation from view $v$ with the noise representation associated with view $w$ to reconstruct the acoustic features of view $w$:
\begin{equation}
\widehat{\bm{I}}_i^{(v \rightarrow w)}
= G_{\mathrm{dec}}\left(
\bm{S}_i^{(v)}, \bm{Z}_i^{(w)}
\right),
\qquad v \neq w,
\end{equation}
where $G_{\mathrm{dec}}$ is shared across all reconstruction operations. Within the decoder, the speech representation is downsampled to match the time--frequency resolution of the noise representation. The two representations are concatenated along the channel dimension and processed by dilated residual blocks. Upsampling layers subsequently restore the target resolution to produce the reconstructed log-Mel filterbank features. For computational efficiency, the decoder receives only the final encoder outputs, without intermediate encoder-to-decoder skip connections

Different from self-reconstruction, the target view contains a different noise realization from the speech encoder's input. The target-view noise representation therefore supplies information unavailable from the source view alone, encouraging the decoder to exploit information from both branches. Since the views share the same underlying speech segment, cross-reconstruction enables the speech branch to preserve shared speech information while reducing its dependence on the source-view's noise.

The cross-reconstruction loss is averaged over all pairs of distinct views:
\begin{equation}
    \mathcal{L}_{\mathrm{cross}}
    = \frac{1}{BV(V-1)}
    \sum_{i=1}^{B}
    \sum_{v=1}^{V}
    \sum_{\substack{w=1 \\ w\neq v}}^{V}
    \ell_{\mathrm{rec}}\left(
        \widehat{\bm{I}}_i^{(v\rightarrow w)},
        \bm{I}_i^{(w)}
    \right),
\end{equation}
where $B$ denotes the mini-batch size and $\ell_{\mathrm{rec}}$ is the reconstruction criterion.
\subsection{Multi-View Contrastive Learning}
\label{sec:multi_view_contrastive}
\begin{figure}[t]
    \centering
    \includegraphics[width=0.95\linewidth]{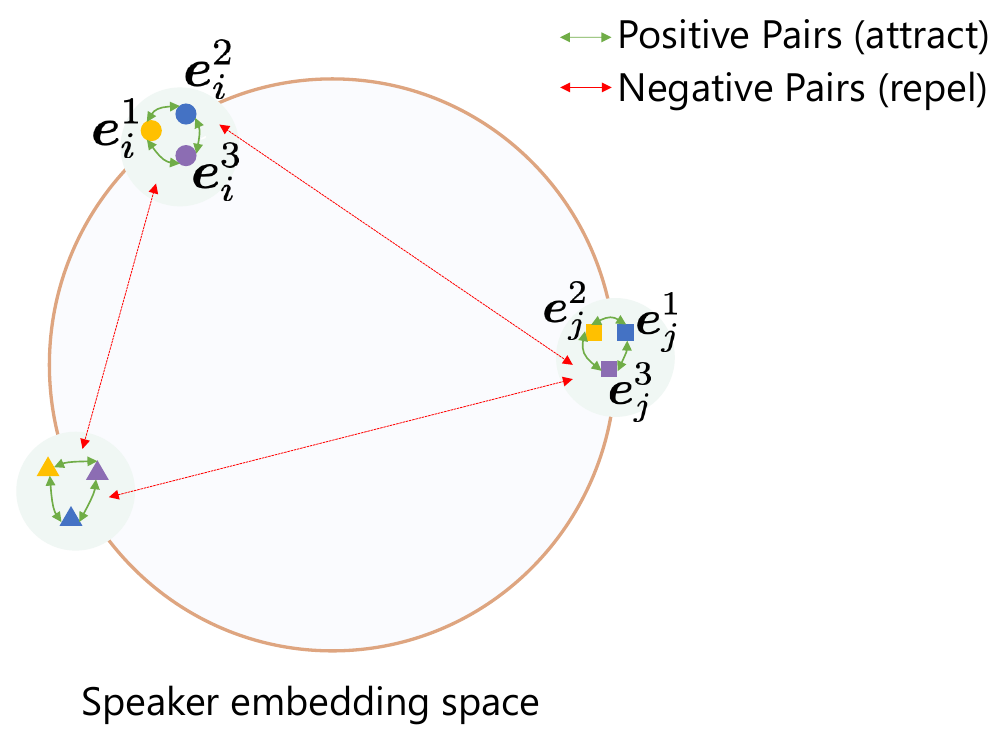}
    \caption{Illustration of the multi-view supervised contrastive objective. For each anchor, all other views from the same speaker are treated as positives, including those derived from different speech segments, while views from different speakers serve as negatives.}
    \label{fig:sup_con}
\end{figure}
To encourage speaker embedding consistency across noise conditions, we introduce a multi-view supervised contrastive objective, as shown in Fig.~\ref{fig:sup_con}. Given the speech representation $\bm{S}_i^{(v)}$ of view $v$ from segment $\bm{x}_i$, after applying temporal mean normalization and passing the resulting representation $\widetilde{\bm{S}}_i^{(v)}$ to the speaker encoder, the outputted embedding after $\ell_2$-normalization is $\bm{e}_i^{(v)}=f_{\theta}(\widetilde{\bm{S}}_i^{(v)})$.

For each anchor $\bm{e}_i^{(v)}$, all other views from the same speaker form the positive set
\begin{equation}
    \mathcal{P}_{i,v}
    =
    \left\{(j,u):y_j=y_i,\;(j,u)\neq(i,v)\right\}.
\end{equation}
At the same time, views from different speakers form the negative set
$\mathcal{N}_i=\{(j,u):y_j\neq y_i\}$, where $1\leq j\leq B$ and $1\leq u\leq V$. The comparison set is $\mathcal{A}_{i,v}=\mathcal{P}_{i,v} \cup \mathcal{N}_i$, containing all views except the anchor itself. The supervised contrastive loss is defined as
\begin{equation}
\begin{aligned}
    \mathcal{L}_{\mathrm{contrast}}
    ={}&-\frac{1}{BV}
    \sum_{i=1}^{B}\sum_{v=1}^{V}
    \frac{1}{|\mathcal{P}_{i,v}|} \\&
    \sum_{(j,u)\in\mathcal{P}_{i,v}}
    \log
    \frac{
        \exp\left(\operatorname{sim}
        (\bm{e}_i^{(v)},\bm{e}_j^{(u)})/\tau\right)
    }{
        \displaystyle\sum_{(k,r)\in\mathcal{A}_{i,v}}
        \exp\left(\operatorname{sim}
        (\bm{e}_i^{(v)},\bm{e}_k^{(r)})/\tau\right)
    }.
\end{aligned}
\end{equation}
where $\operatorname{sim}(\cdot,\cdot)$ denotes cosine similarity between speaker embeddings and $\tau$ is a temperature parameter that controls the sharpness of the similarity distribution. Since the embeddings are $\ell_2$-normalized, cosine similarity is equivalent to their inner product.

Unlike the pairwise embedding alignment used in prior studies, this objective contrasts multiple same-speaker positives against different-speaker negatives, encouraging intra-speaker compactness across speech segments and noise conditions while promoting inter-speaker separation.
\subsection{Joint Optimization}

During Stage II, the speaker encoder $f_{\theta}$ and speaker classifier are initialized with the parameters learned in Stage I and fine-tuned jointly with the disentanglement module. Each speech representation $\bm{S}_i^{(v)}$ is mean-normalized along the time dimension to obtain $\widetilde{\bm{S}}_i^{(v)}$ before speaker embedding extraction. The speaker classification loss is averaged over the mini-batch and all noisy views:
\begin{equation}
    \mathcal{L}_{\mathrm{spk}}
    = \frac{1}{BV}
    \sum_{i=1}^{B}
    \sum_{v=1}^{V}
    \ell_{\mathrm{AAM}}\left(
        f_{\theta}(\widetilde{\bm{S}}_i^{(v)}), y_i
    \right),
\end{equation}
where $\ell_{\mathrm{AAM}}$ denotes the per-sample AAM softmax loss computed using the speaker classifier and speaker label $y_i$.

The overall training objective is
\begin{equation}
    \mathcal{L}
    = \mathcal{L}_{\mathrm{spk}}
    + \lambda_{\mathrm{cross}}\mathcal{L}_{\mathrm{cross}}
    + \lambda_{\mathrm{contrast}}\mathcal{L}_{\mathrm{contrast}},
\end{equation}
where $\lambda_{\mathrm{cross}}$ and $\lambda_{\mathrm{contrast}}$ control the contributions of the cross-reconstruction and multi-view contrastive losses, respectively. Cross-reconstruction updates the speech encoder, noise encoder, and decoder. Speaker classification updates the speech encoder, speaker encoder, and speaker classifier, whereas the contrastive objective updates only the speech encoder and speaker encoder. The speech encoder therefore receives supervision from all three objectives. Together, these objectives encourage the preservation of shared speech information, speaker discrimination, and intra-speaker consistency across speech segments and noise conditions.

At inference, the noise encoder, decoder, and speaker classifier are discarded. Given the acoustic features $\bm{I}$ of an input utterance, the speech encoder produces $\bm{S}=E_{\mathrm{s}}(\bm{I})$. After temporal mean normalization, the resulting representation $\widetilde{\bm{S}}$ is passed to the speaker encoder:
\begin{equation}
    \bm{e}=f_{\theta}(\widetilde{\bm{S}}).
\end{equation}
Only the speech encoder and speaker encoder are retained for embedding extraction; neither a noise reference nor reconstruction computation is required.

Overall, the proposed framework combines cross-reconstruction with speaker-discriminative training to encourage noise-robust speech representations, while requiring only the speech encoder and speaker encoder during inference.

\section{Experimental Setup}

\subsection{Datasets}

\paragraph{VoxCeleb1}
VoxCeleb1 \cite{nagrani2020voxceleb} is a large-scale speaker recognition dataset collected from celebrity interviews on YouTube. The recordings vary in background interference, recording channels, and speaking styles. We used the development set (Vox1-dev), which contains 148,642 utterances from 1,211 speakers, for both speaker encoder pretraining and subsequent joint training. Although Vox1-dev contains fewer speakers than Vox2-dev, it includes speakers with diverse characteristics. We trained our models on Vox1-dev to follow the training protocol of prior studies and enable direct comparison with their reported results.

Evaluation follows the original VoxCeleb1 verification protocol (Vox1-O), whose speakers are disjoint from those in Vox1-dev. We refer to the original Vox1-O recordings as the clean condition because no additional noise was injected, although the recordings may contain background interference. All noise-contaminated versions of Vox1-O retain the original verification trial list.

\paragraph{MUSAN}
MUSAN \cite{snyder2015musan} provides noise, music, and speech recordings for data augmentation. We partitioned these recordings into non-overlapping training and test subsets. The training subset was used for additive noise augmentation, whereas the held-out test subset was used to construct noise-contaminated Vox1-O evaluation sets under noise, music, and babble conditions. Babble noise was generated by mixing multiple speech recordings. Evaluation SNRs range from $-15$ to $15$~dB.

\paragraph{Room impulse responses}
Room impulse responses (RIRs) \cite{ko2017study} were used to simulate reverberation during training by convolving speech segments with sampled RIRs. In this work, sampled RIRs are convolved with speech segments to simulate reverberation during training and expose the speaker encoder to variations in room acoustics.

\paragraph{Non-speech noise}
The non-speech noise collection used in \cite{hu2010tandem} comprises 100 interference sounds covering diverse environmental conditions, including crowd noise, wind, bird chirps, and ambulance alarms. These recordings provide an additional source of acoustic interference beyond the MUSAN corpus. We reserved this collection exclusively for evaluation and mixed its noise recordings with Vox1-O utterances to construct out-of-domain test sets. This protocol assesses generalization to a noise corpus not used during training. The original Vox1-O verification trial list was retained for all MUSAN-based and non-speech-noise evaluation sets.
\subsection{Acoustic Feature Extraction and Data Augmentation}

We extracted 80-dimensional log-Mel filterbank features from each speech segment and, when required by the noise encoder, from the corresponding scaled additive noise. Features were computed using a 25-ms analysis window and a 10-ms frame shift. Each Mel bin was then mean-normalized along the time axis.

In the first training stage, speech segments were augmented with reverberation or additive interference before feature extraction. Reverberation was simulated by convolving speech with simulated room impulse responses (RIRs) for small and medium-sized rooms. In the second stage, we generated multiple noisy views of each speech segment using independently sampled additive interference and omit reverberation for simplicity. For ambient noise, music, and babble, the training SNRs range from $-5$ to $15$~dB in both stages. All additive interference used during training was drawn from the training partition of MUSAN; the held-out partition is reserved for evaluation.

\subsection{Network Architecture}
In Stage I, we trained a 512-channel ECAPA-TDNN speaker encoder \cite{desplanques2020ecapa} using the AAM softmax loss. The encoder takes 80-dimensional log-Mel filterbank features as input and comprises a frame-level feature extractor, attentive statistics pooling, and an embedding projection layer. The output dimension of the speaker classifier is consistent with the number of training speakers.

In Stage II, the pretrained ECAPA-TDNN was
jointly fine-tuned with the disentanglement module, which comprises
a speech encoder, a noise encoder, and a shared reconstruction
decoder. The two encoders employed ResNet-based architectures with
independent parameters, while each encoder shared its parameters
across all augmented views. The speech encoder contained four
residual stages with $(3,3,1,4)$ blocks and channel dimensions
of $(24,48,64,96)$, respectively. It preserved the input
time--frequency resolution and produces a single-channel
representation compatible with the input dimensions of the
speaker backbone. The noise encoder processed the injected
noise features through three residual stages with $(3,3,4)$
blocks and channel dimensions of $(24,48,96)$. The first block
of each stage downsampled both the temporal and frequency axes
with a stride of two, yielding an eight-channel noise
representation at approximately one-eighth of the input
resolution along each axis. Both encoders used temporally dilated
residual convolutions to capture multi-scale contextual information.

The shared decoder first downsampled the speech representation
through three convolutional blocks with output channel dimensions
of $(8,16,16)$. The noise representation was bilinearly resized
when necessary and concatenated with the speech bottleneck along
the channel dimension. A $1\times1$ convolution projected the
resulting 24-channel representation to 16 channels. Five residual
blocks with temporal dilation rates of $(1,2,4,8,16)$ process the
fused features. A residual context module subsequently expanded
the channel dimension to 96, applied four residual blocks with
dilation rates of $(1,2,4,8)$, and projected the features back
to 16 channels. Three transposed-convolutional blocks then
upsampled the features, followed by a single-channel output
projection and spatial alignment when required.
Group normalization and SiLU activations were used in the hidden
convolutional blocks. No intermediate encoder-to-decoder skip
connections were employed. Table~\ref{tab:disentangle_arch}
summarizes the architecture.

During joint training, the cross-reconstruction loss updated
the speech encoder, noise encoder, and decoder. The speaker
classification loss updated the speech encoder, ECAPA-TDNN,
and speaker classifier, whereas the supervised contrastive loss
updated the speech encoder and ECAPA-TDNN through the speaker
embeddings. Clean speech features were additionally passed
directly to ECAPA-TDNN for classification and contrastive
learning. At inference, only the speech encoder and ECAPA-TDNN
are retained. The speech encoder output was mean-normalized
temporally before entering ECAPA-TDNN; the noise
encoder, reconstruction decoder, and speaker classifier
were discarded.
\begin{table}[t]
\centering
\caption{Architecture of the disentanglement module.
Channel sequences follow execution order. The speech encoder
is retained at inference; the other modules are training-only.}
\label{tab:disentangle_arch}
\small
\setlength{\tabcolsep}{3pt}
\renewcommand{\arraystretch}{1.12}
\resizebox{0.9\columnwidth}{!}{%
\begin{tabular}{@{}llcc@{}}
\toprule
Module & Structure & Channels & Params (M) \\
\midrule
\multirow{3}{*}{\shortstack[l]{Speech\\encoder}}
 & Input Conv & 24 & \multirow{3}{*}{0.86} \\
 & Residual stages $(3,3,1,4)$
 & $24 \to 48 \to 64 \to 96$ & \\
 & Output Conv & 1 & \\
\midrule
\multirow{3}{*}{\shortstack[l]{Noise\\encoder}}
 & Input Conv & 24 & \multirow{3}{*}{0.78} \\
 & Residual stages $(3,3,4)$
 & $24 \to 48 \to 96$ & \\
 & Output Conv & 8 & \\
\midrule
\multirow{6}{*}{Decoder}
 & Downsampling $\times 3$ & $8 \to 16 \to 16$
 & \multirow{6}{*}{0.72} \\
 & Concatenation and projection & $24 \to 16$ & \\
 & Residual blocks $\times 5$ & 16 & \\
 & Residual context module & $16 \to 96 \to 16$ & \\
 & Upsampling $\times 3$ & $16 \to 8 \to 8$ & \\
 & Output Conv & 1 & \\
\midrule
\multicolumn{3}{l}{Total params.} & 2.36 \\
\multicolumn{3}{l}{Inference params.} & 0.86 \\
\bottomrule
\end{tabular}%
}

\smallskip
\begin{minipage}{\columnwidth}
\end{minipage}
\end{table}
\subsection{Training Configuration}

Both stages used 2-second speech segments and ran for 80 epochs with the Adam optimizer. The learning rate was initialized to $1e^{-3}$ at the start of each stage and multiplied by $0.95$ every five epochs. The AAM softmax loss used an angular margin of $0.2$ and a scale factor of $30$ in both stages.

In the first stage, the speaker encoder and classifier were trained using a single input view per segment and a mini-batch size of 256. The model saved at the last epoch was used to initialize both the speaker encoder and the classifier for the second stage. They were then fine-tuned jointly with the disentanglement module using multiple noisy views per segment and a mini-batch size of 64. The cross-reconstruction loss was computed as the mean squared error (MSE) between the reconstructed and target log-Mel filterbank features, with its weight $\lambda_{\mathrm{cross}}$ set to 1. $\lambda_\mathrm{contrast}$ was set to 0.2.
\subsection{Evaluation Metrics}
Speaker embeddings were $\ell_2$-normalized, and similarity scores were computed using cosine similarity between enrollment and test embeddings. Performance was evaluated using the equal error rate (EER), defined as the error rate at which the false acceptance and false rejection rates are equal. Lower EER indicates better performance.
\section{RESULTS AND DISCUSSIONS}

\begin{table*}[ht]
\caption{Comparison of EERs (\%) on Vox1-O under in-domain MUSAN noise. The numbers under Noise, Music, and Babble indicate the test SNRs in $dB$. The lowest and second-lowest EERs in each column are shown in bold and underlined, respectively.}
\centering
\small
\setlength{\tabcolsep}{4pt}
\begin{tabularx}{0.93\textwidth}{c | c | c | *{3}{>{\centering\arraybackslash}X} | *{3}{>{\centering\arraybackslash}X} | *{3}{>{\centering\arraybackslash}X} | >{\centering\arraybackslash}X}
\toprule
\multirow{2}*[-0.5ex]{Row} & \multirow{2}*[-0.5ex]{Framework} & \multirow{2}*[-0.5ex]{Clean} & \multicolumn{3}{c}{Noise} & \multicolumn{3}{c}{Music} & \multicolumn{3}{c|}{Babble} & \multirow{2}*[-0.5ex]{Average}\\
\cmidrule(lr){4-6} \cmidrule(lr){7-9} \cmidrule(lr){10-12}
& & & 0 & 5 & 10 & 0 & 5 & 10 & 0 & 5 & 10 & \\
\midrule
1 & Baseline 1 & 3.00 & 8.56 & 5.73 & 4.67 & 8.90 & 5.49 & 4.20 & 13.80 & 6.01 & 4.32 & 6.47\\
2 & Baseline 2 & 2.76 & 7.86 & 5.36 & 4.31 & 7.28 & 4.98 & 3.86 & 10.75 & 6.26 & 3.91 & 5.73\\
3 & NDML \cite{sun2023noise} & 2.90 & 10.24 & 6.96 & 5.02 & 10.84 & 6.52 & 4.66 & 10.96 & 6.13 & 4.28 & 6.85\\
4 & Cai \textit{et al.} \cite{cai2020within} & 3.12 & 7.34 & 5.65 & 4.35 & 7.79 & 5.23 & 4.11 & 11.78 & 5.97 & 4.44 & 5.98\\
5 & VoiceID \cite{shon19b_interspeech} & 2.61 & 6.38 & 4.64 & 3.87 & 6.35 & 4.38 & 4.36 & 9.45 & 4.76 & 3.59 & 5.04 \\
6 & NDAL \cite{xing24_interspeech} & 2.63 & \underline{5.87} & \underline{4.19} & 3.53 & 7.07 & 4.77 & 3.70 & \textbf{6.80} & \textbf{4.43} & 3.66 & 4.67 \\
7 & ExU-Net \cite{kim22b_interspeech} & 2.76 & 6.80 & 5.23 & 4.07 & 7.35 & 4.90 & 3.69 & 9.57 & 5.52 & 4.06 & 5.40 \\
8 & Diff-SV \cite{kim2024diff}  & \textbf{2.35} & 6.01 & 4.52 & \textbf{3.49} & \underline{6.04} & \underline{3.96} & \underline{3.10} & 8.74 & \underline{4.51} & \textbf{3.33} & \underline{4.61} \\
9 & CRND (proposed) & \underline{2.53} & \textbf{5.60} & \textbf{4.11} & \underline{3.52} & \textbf{4.70} & \textbf{3.80} & \textbf{3.02} & \underline{8.14} & 5.10 & \underline{3.56} & \textbf{4.41} \\
\bottomrule
\end{tabularx}
\label{table:1}
\end{table*}
\subsection{Performance under In-Domain Noise on Vox1-O}

Table~\ref{table:1} compares CRND with existing approaches on Vox1-O under clean and in-domain MUSAN conditions. The first two rows report the results for the pretrained speaker encoder before and after fine-tuning on noisy speech. The comparison shows that fine-tuning could further improve robustness against various noise. More importantly, CRND achieves the lowest average EER among the evaluated methods and consistently outperforms the pretrained baseline across all test conditions. It also achieves the second-lowest EER on clean speech, indicating that its gains under noisy conditions are achieved without sacrificing clean-condition performance relative to the pretrained baseline.

Specifically, CRND performs particularly well under noise and musice, achieving the lowest EER at the two lower SNRs for both interference types. Under Babble, it substantially improves upon the baseline and ranks second at the lowest SNR. NDAL (Row 6) achieves lower EERs at the two lower babble SNRs, while Diff-SV performs best at the highest SNR. These results show that CRND's advantage is most consistent under noise and music. Babble may pose a distinct challenge because competing speech can carry speaker cues that are difficult to separate from those of the target speaker.

NDML \cite{sun2023noise} in Row 3 and NDAL in Row 6 \cite{xing24_interspeech} are the most closely related methods, as both use self-reconstruction as an auxiliary objective for noise disentanglement. NDML reconstructs acoustic features and incorporates distribution optimization, whereas NDAL reconstructs noisy speaker embeddings and additionally uses clean--noisy alignment and adversarial training. CRND reconstructs the acoustic features of one noisy view using its noise representation and the speech representation from another view of the same segment. This pairing encourages the speech encoder to retain information shared across views and rely less on noise specific to its input. CRND achieves a lower average EER than both methods, although their comparison does not isolate the effect of the reconstruction objective.
\begin{figure*}[t]
    \centering
    \includegraphics[width=\textwidth]{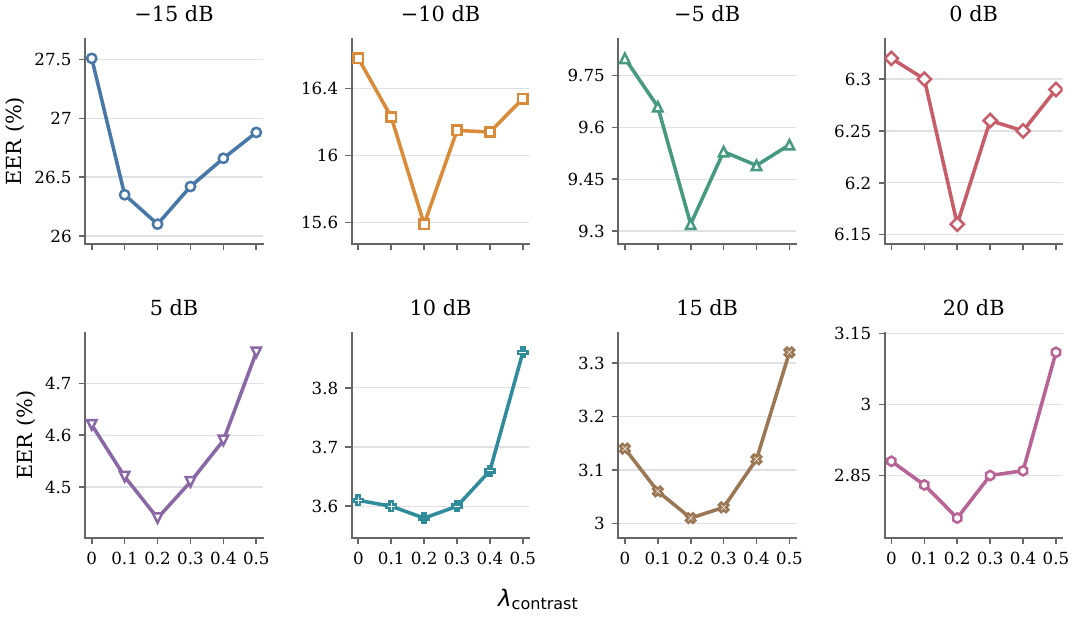}
    \caption{Effect of the $\lambda_\mathrm{contrast}$ on
    EER under Non-speech interference at SNRs from $-15$ to
    $20$~dB.}
    \label{fig:supcon_weight}
\end{figure*}
CRND also keeps the inference pipeline simple. Diff-SV \cite{kim2024diff} uses iterative denoising, and ExU-Net \cite{kim22b_interspeech} applies a dedicated enhancement front-end before speaker embedding extraction. CRND adds a lightweight speech encoder with 0.86 million parameters, increasing the inference parameter count by approximately 10\% relative to the speaker encoder alone. The noise encoder and reconstruction decoder are used only during training, so inference requires neither feature reconstruction nor iterative refinement.
\subsection{Performance under Out-of-Domain Noise on Vox1-O}
Table~\ref{tab:non_speech_results} presents results on Vox1-O corrupted with non-speech noise from a corpus excluded from training. It is found that CRND achieves the lowest EER at every tested SNR and the lowest average EER across the five conditions. Its absolute improvement over NDAL is largest at the lowest SNR and narrows as the SNR increases, suggesting that the benefit of CRND is more pronounced when the unseen interference is stronger.

For the two previous methods that relied on self-reconstruction for noise disentanglement, NDAL consistently improves upon the pretrained baseline, whereas NDML yields higher EERs than the baseline at every tested SNR, showing that initializing the speaker encoder from a pretrained speaker encoder is better than training it from scratch. CRND improves upon both methods across all five conditions. Together with the in-domain results, these findings indicate that the gains of CRND extend beyond the noise corpus used for training.
\subsection{Performance at Low SNRs}
\begin{figure*}[t]
    \centering
    \includegraphics[width=0.85\linewidth]{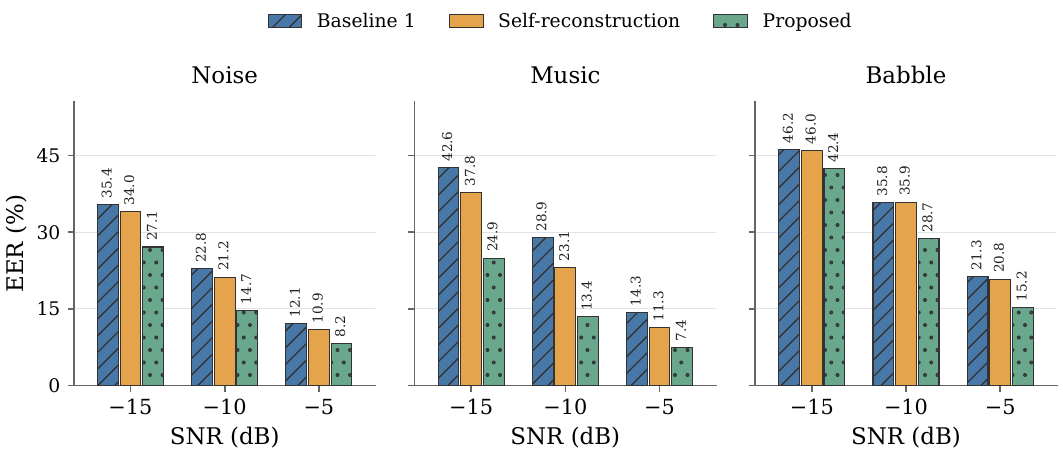}
    \caption{EERs (\%) of the baseline, the self-reconstruction variant, and CRND on Vox1-O under MUSAN Noise, Music, and Babble at SNRs of $-15$, $-10$, and $-5$~dB. Lower EER is better.}
    \label{fig:low_snr_musan}
\end{figure*}

Fig.~\ref{fig:low_snr_musan} compares Baseline~1, the
self-reconstruction variant, and CRND on Vox1-O under MUSAN
interference at $-15$, $-10$, and $-5$~dB. CRND achieves the
lowest EER in all nine conditions. It reduces the mean EER from
28.82\% for Baseline~1 and 26.78\% for the self-reconstruction
variant to 20.22\%, corresponding to relative reductions of
29.8\% and 24.5\%, respectively. At $-15$~dB, CRND reduces the
mean EER across the three interference types by 24.0\% relative
to Baseline~1. The largest absolute reduction occurs under
Music at this SNR, where the EER falls from 42.6\% to 24.9\%.

The self-reconstruction variant consistently improves upon
Baseline~1 under noise and music, but yields nearly identical
EERs under Babble at $-15$ and $-10$~dB. Under babble, CRND
reduces the EER relative to the self-reconstruction variant by
3.6, 7.2, and 5.6 percentage points at $-15$, $-10$, and
$-5$~dB, respectively. These gains support the use of
cross-reconstruction for speaker verification in the presence
of competing speech. The EER of 42.4\% under babble at
$-15$~dB indicates that verification remains difficult in this
condition.
\subsection{Effect of the Supervised Contrastive Loss Weight}
\label{sec:supcon_weight}

We investigate the sensitivity of CRND to the supervised contrastive loss weight, $\lambda_{\mathrm{contrast}}$, on the non-speech evaluation set at SNRs ranging from $-15$ to $20$~dB. As shown in Fig.~\ref{fig:supcon_weight}, gradually increasing $\lambda_{\mathrm{contrast}}$ from 0 to 0.2 could substantially improve SV performance, especially under low SNR scenarios, whereas further increases lead to degradation. Among the evaluated settings, $\lambda_{\mathrm{contrast}}=0.2$ achieves the lowest EER at all eight SNR levels, demonstrating the benefit of incorporating supervised contrastive learning into CRND.

These results suggest that supervised contrastive learning could complements speaker discrimination and cross-reconstruction by promoting intra-speaker consistency across clean and noisy observations. However, increasing the weight to $0.5$ yields higher EERs than the no-contrastive baseline at SNRs from $5$ to $20$~dB, suggesting that excessive weighting may compromise the balance among the training objectives.

\subsection{Ablation Studies}

\begin{figure*}[t]
    \centering
    \includegraphics[width=0.85\linewidth]{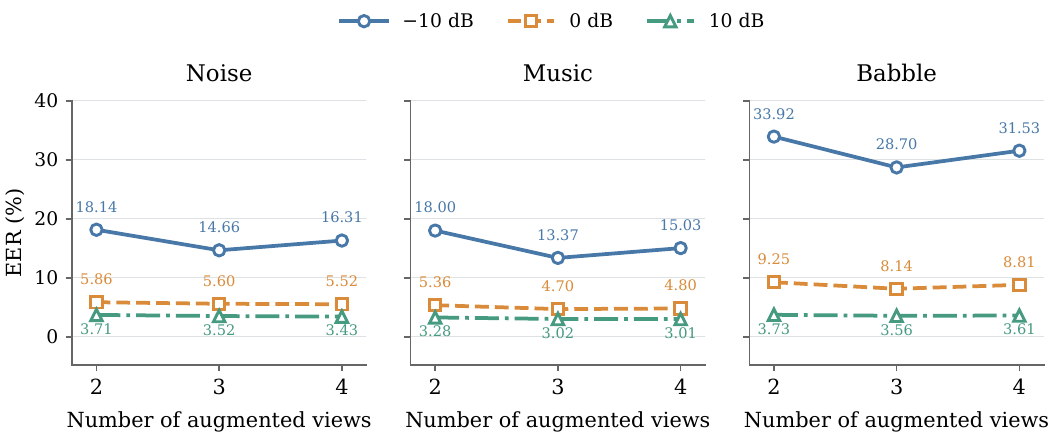}
    \caption{Effect of the number of augmented views on SV performance under noise, music, and babble interferences at SNRs of $-10$, $0$, and $10$~dB. Lower EER is better.}
    \label{fig:augmented_views}
\end{figure*}

To assess the effect of the number of augmented views, we evaluate CRND with $V \in \{2,3,4\}$. As shown in Fig.~\ref{fig:augmented_views}, increasing $V$ from 2 to 3 yields a clear reduction in EER. An additional view exposes the model to another noise realization of the same speech segment and provides more cross-view reconstruction pairs and contrastive comparisons. This may strengthen the supervision for preserving shared speech information and learning noise-robust speaker embeddings.

Adding a fourth view, however, provides only marginal gains, indicating diminishing returns within the tested range. Meanwhile, the number of cross-reconstruction pairs grows from 2 to 6 and then to 12 as $V$ increases from 2 to 3 and 4, respectively, increasing the reconstruction workload during training. We therefore adopt $V=3$ as the default configuration to balance SV performance and training efficiency. Since all views share the same modules, changing $V$ affects neither the model parameter count nor the inference procedure.

\begin{table}[t]
\centering
\caption{Comparison of EERs (\%) on Vox1-O under out-of-domain non-speech noise at test SNRs ranging from 0 to 20~$dB$.}
\label{tab:non_speech_results}
\small
\setlength{\tabcolsep}{3.3pt}
\renewcommand{\arraystretch}{1.15}
\begin{tabular}{@{}c|lcccccc@{}}
\toprule
\multirow{2}{*}{Row}
& \multirow{2}{*}{Method}
& \multicolumn{5}{c}{SNR (dB)}
& \multirow{2}{*}{Avg.} \\
\cmidrule(lr){3-7}
& & 0 & 5 & 10 & 15 & 20 & \\
\midrule
1 & Baseline
& 12.54 & 8.19 & 6.03 & 4.90 & 4.32 & 7.20 \\
2 & NDML \cite{sun2023noise}
& 20.49 & 15.09 & 11.96 & 9.96 & 8.64 & 13.23 \\
3 & NDAL \cite{xing24_interspeech}
& 7.57 & 5.49 & 4.03 & 3.36 & 2.99 & 4.69 \\
\midrule
4 & CRND
& \textbf{6.16} & \textbf{4.44} & \textbf{3.58} & \textbf{3.01} & \textbf{2.76} & \textbf{3.99} \\
\bottomrule
\end{tabular}
\end{table}

\subsection{$t$-SNE Visualization of Speaker Embeddings}
\begin{figure}[t]
    \centering
    \includegraphics[width=\columnwidth]{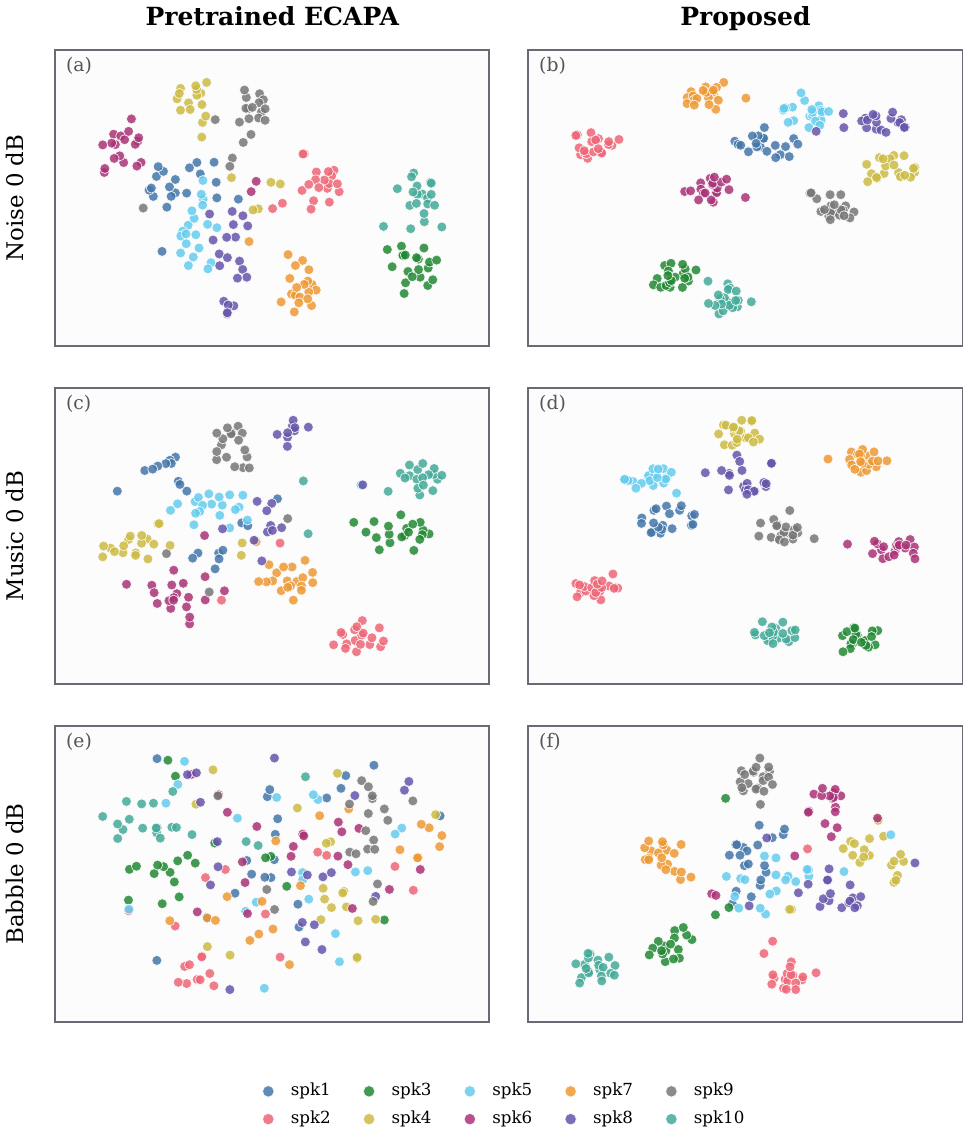}
    \caption{$t$-SNE visualizations of speaker embeddings under noise,
    music, and babble interference at $0$~dB. The left and right columns
    correspond to the pretrained ECAPA-TDNN and the proposed method,
    respectively. Identical utterances from 10 speakers, with 20
    utterances per speaker, are used across all conditions.
    Colors indicate speaker identities.}
    \label{fig:tsne}
\end{figure}

To further investigate the discriminative power of the speaker embeddings, we select 10 speakers from the test set, with 20 utterances per speaker, and visualize their embeddings using t-SNE. As shown in Fig.~\ref{fig:tsne}, the proposed method produces more distinct speaker-wise clusters than the pretrained baseline under noise and music interference. Utterances from the same speaker appear more closely grouped, while clusters associated with different speakers exhibit clearer boundaries. This pattern is consistent with the intended effects of speaker classification and multi-view contrastive learning, which encourage speaker discrimination and intra-speaker consistency.

Babble presents a more challenging condition. The baseline embeddings show substantial overlap among speakers, making individual identities difficult to distinguish in the $t$-sne plots. The proposed method produces more recognizable speaker clusters, suggesting improved preservation of identity-related information in the presence of competing speech. Nevertheless, some identities remain intermixed, indicating that babble continues to pose a challenge despite the improvement.

Overall, the visualizations complement the verification results by suggesting improved speaker separation across the evaluated interference conditions.
\section{Conclusion}
We have presented CRND for noise-robust speaker verification. By combining cross-reconstruction with multi-view contrastive learning, CRND encourages speech--noise separation and speaker embedding consistency across noise conditions. Experiments on Vox1-O demonstrated its effectiveness under both in-domain and out-of-domain noise, with improvements over self-reconstruction persisting at low SNRs. The auxiliary noise encoder and decoder are required only during training, leaving a lightweight inference pipeline.

\bibliographystyle{IEEEtrans}
\bibliography{refs}

 




\vfill

\end{document}